\documentclass[12pt,twocolumn]{aastex701}
\usepackage{psfig,epsfig,amsfonts,amsmath,amssymb,graphicx,morefloats,appendix,tensor}
\usepackage{color}
\usepackage{natbib}
\usepackage{hyperref}
\usepackage{subfigure}
\usepackage{array}
\newcommand{\paddedstack}[1]{\shortstack[l]{\rule{0pt}{3.2ex}#1}}

\begin{document}

\title{Two New Transiting Exocomet Systems from TESS: A Complete Survey of Extreme Debris Disks}

\author[orcid=0000-0003-1946-4852]{Aislyn Bell}
\affiliation{William H. Miller III Department of Physics \& Astronomy, Johns Hopkins University, 3400 N. Charles Street, Baltimore, MD 21218, USA}
\email{abell79@jh.edu} 

\author[0000-0001-7891-8143]{Meredith A. MacGregor}
\affiliation{William H. Miller III Department of Physics \& Astronomy, Johns Hopkins University, 3400 N. Charles Street, Baltimore, MD 21218, USA}
\email{mmacgregor@jhu.edu}

\author[0000-0002-0583-0949]{Ward S. Howard}
\affil{Department of Astrophysical \& Planetary Sciences, University of Colorado, 2000 Colorado Avenue, Boulder, CO 80309, USA}
\affil{NASA Hubble Fellowship Program Sagan Fellow}
\email{Ward.Howard@colorado.edu}

\author[0009-0006-5310-6855]{Adalyn Gibson}
\affiliation{Department of Physics and Astronomy, Michigan State University, East Lansing, MI 48824, USA}
\email{gibso301@msu.edu}

\author[0000-0001-6320-2230]{Tobin M. Wainer}
\affiliation{Space Telescope Science Institute, 3700 San Martin Drive, Baltimore, MD, 21218, USA}
\email{twainer@stsci.edu}

\author[0000-0002-0726-6480]{Darryl Z. Seligman}
\affiliation{Department of Physics and Astronomy, Michigan State University, East Lansing, MI 48824, USA}
\email[show]{dzs@msu.edu}  

\author[orcid=0000-0002-9464-8101,sname='Feinstein']{Adina D. Feinstein}
\altaffiliation{Schmidt FirstLight Fellow}
\affiliation{Department of Physics and Astronomy, Michigan State University, East Lansing, MI 48824, USA}
\email{adina@msu.edu}

\begin{abstract}
We report the discovery and confirmation of two new systems of transiting exocomets, WISE J045959.96-084136.7 and TYC 8830-410-1, doubling the number of transiting exocomet systems. These systems were detected through comprehensive analysis of archival TESS data of extreme debris disk hosts, which are hypothesized to be undergoing a transient period of increased dynamical activity that could perturb planetesimals. We identify 76 distinct exocomet transits in J045959.96-084136.7 across three sectors of TESS data with absorption depths of 1-17\% and a corresponding transit rate of 0.71 comets day$^{-1}$. In contrast, we identify 3 exocomet transits and 29 undefined transiting debris events around TYC 8830-410-1, corresponding to an exocomet transit rate of 0.038 day$^{-1}$ and a total debris transit rate of 0.4 transits day$^{-1}$.  The radius frequency distribution of transiting events in both systems are well fit by broken power laws of different slopes and breaking points. The exocomets orbiting J045959 are fit by a broken power law with a slope of $\gamma_{R<break}= 0.12\pm0.52 $ below the break point at 1.88 km and $\gamma_{R>break} = 4.7\pm2.4$ above the break point. The debris around TYC-8830 is comparably well fit by a broken power law 
$\gamma_{R<break}=0.28\pm1.98$ below the break point of 3.37 km and $\gamma_{R>break}=4.1\pm6.1$ above the break point. Both systems exhibit a broader range of transit morphologies than previously identified for exocomets.

\end{abstract}

\section{Introduction}
\label{sec:intro}

In recent years, debris disks have emerged as promising targets in which to search for extrasolar planetesimals. Larger planetesimals in debris disks (asteroids and comets) in an inferred `birth ring' collide and grind down through a collisional cascade into dust grains \cite[e.g.,][]{beust:2006,strubbe:2006}. A subset of systems within this broader group exhibit stochastic increases in their infrared flux along with high fractional dust luminosities ($f\geq10^{-2}$) earning them the title of `extreme' debris disks or EDDs  \citep{meng:2014,meng:2015,su:2019,su:2020,rieke:2021,moor:2021,moor:2022}.  Planetesimals and planets undergoing violent collisions releasing massive amounts of dust into the system offer a plausible explanation for this variability (\citealt{Su:2026} and references therein). Moreover, several of these systems exhibit irregular dips in optical surveys which have been attributed to large transiting dust clumps or planetesimal fragments and provides further evidence towards this hypothesis \citep{gaidos:2019,powell:2021,melis:2021}. Frequent collisions of this magnitude could serve as an effective perturbing force to increase the orbital eccentricity of exocomets and thereby decrease their perihelion distance. This perturbation, as well as the influx of material produced by a highly collisional environment, makes these systems attractive targets for exocomet searches. 

Extrasolar comets (exocomets) are extrasolar analogs of solar system comets believed to have formed beyond the water ice line of their host stars and were scattered into the inner system through dynamical interactions. These objects sometimes orbit on star-grazing trajectories that evaporate the planetesimals thus earning the name `falling evaporating bodies' (FEBs). The majority of exocomet systems have been detected through secondary absorption features in stellar absorption lines, most commonly in Ca II H and K lines and the Na I doublet \cite[e.g.,][]{montgomery2012,rebollido2020, rebollido:2023}, but a few systems (namely $\beta$ Pic and RZ Psc) have been detected through transit photometry of individual exocomets \citep{zieba:2019,lecavelier:2022,heller:2024,gibson2025}.  

Exocomet transits exhibit a distinctive asymmetric shape in time-series photometry: optically thick dust from the coma, gas and dust forming around the nucleus, causes a sharp initial drop in brightness, and the comparably optically thin dust of the cometary tail creates a gradual decay back to baseline quiescent flux. The transit duration and absorption depth can be directly measured by the transit, and some works have suggested that these properties can hint at the comet's bulk composition \citep{kalman:2024, lecavelier:2022, gibson2025, Lecaveliel:1999}. With enough transits an exocomet size distribution can be constructed, revealing the collisional cascade of the system \citep{lecavelier:2022, gibson2025}. The orbital distribution of exocomets can also be characterized from the transit duration, which may reveal clues about the delivery of water and organic molecules to the inner planetary region \citep{heller:2024}.

$\beta$ Pictoris and RZ Psc are the only transiting exocomet systems that have been studied in depth. A total of 30 transiting exocomets have been identified in $\beta$ Pictoris, a young ($\sim$23 Myr) A6V star \citep{Mamajek2014}, with a radius distribution that ranges from 1.5--6.7~km. \cite{heller:2024} found that the transit duration of $\beta$ Pictoris' exocomets suggests an orbital density distribution of $\delta \propto a^{\beta}$, where $a$ is the semi-major axis with limits $0.026 \mathrm{AU} < a <2.5 \mathrm{AU}$ and $\beta = -0.15^{+0.05}_{-0.10}$. These limits suggest a very recent origin for the transiting exocomets, as comets orbiting at $a<1\mathrm{AU}$ are expected to have short lifetimes. Simulations by \cite{Torres2026} investigated the time evolution of $\beta$ Pictoris' planetesimals and found them to be in an active yet transitory phase of their assembly, driven by the system's giant planets and massive debris disk. The RZ Psc system, orbiting a young (30-50 Myr) Sun-like (K0V) star \citep{su:2023}, has been studied in less depth than $\beta$ Pictoris. 24 exocomets have been identified in RZ Psc, ranging in size from 1--7~km \citep{gibson2025}. In addition to an exocomet system, RZ Psc hosts an EDD that may drive the observed transits.


Here, we present a study of extreme debris disks (EDDs) in archival Transiting Exoplanet Survey Satellite (TESS) observations to search for exocomet transits.  We report the detection of two new systems of transiting exocomets: WISE J045959.96-084136.7 and TYC 8830-410-1 (hereafter J045959 and TYC-8830, respectively). J045959 was first noticed as a runaway dipper due to the frequent episodic dimming in TESS Sector 5 and ASAS-SN light curves, but further investigation and modeling of the dimming events was not included in prior work \citep{Tajiri2020}. Dimming events were also noted in TYC-8830, but the asymmetry of some transits went unnoticed and thus these events were attributed to dust dippers alone \citep{melis:2021}. Both systems were categorized as variable EDDs from their spectral energy distributions \cite[SEDs,][]{Tajiri2020, melis:2021,moor2024}. Section \ref{sec:observations} presents the observations analyzed and our approach to light curve generation.  Section \ref{sec:analysis} presents a detailed analysis of the identification, modeling, and size distribution for both systems. Section \ref{sec:disc} compares the J045959 and TYC-8830 size distributions to other exocomet systems, presents the orbital distribution of exocomets in J045959, and presents complexities in the observed transit morphologies. Section \ref{sec:conclusion} presents our conclusions. 

\section{Observations and Light Curve Generation}
\label{sec:observations}

We compiled a list of 25 EDD systems (Table \ref{tab:targets}) from \cite{moor:2021} and \cite{moor2024}, supplemented by HD 172555 and Eta Crv from \cite{Lisse2009, lisse2012}. Each target was observed in at least one sector of TESS.  Table \ref{tab:targets} gives details for each of these targets, including coordinates, spectral type, age, and TESS sectors previously observed.  Since most of these EDDs were not originally included as TESS targets of interest, pipeline-reduced Science Processing Operations Center (SPOC) postage-stamp-based light curves are not uniformly available.  In order to adopt a consistent data analysis approach for the entire sample, we use light curves generated with the Quick-Look Pipeline \cite[QLP,][]{QLP2020}. The QLP extracts light curves from full-frame images for all stars in the TESS Input Catalog (TIC) with a TESS magnitude $\ge$13.5 mag. QLP light curves are automatically generated by the TESS Science Office for each sector of data and made publicly available on MAST. We additionally mask out any data points with a normalized flux above $\sim1.02$ to remove flares and any outliers originating from instrument systematics. Two systems -- J045959 and TYC 8830 -- yielded detections of new exocomet transits.  Additional details on the data and analysis for these two systems is provided below.

\begin{deluxetable}{lccccccc}
\tablecaption{Extreme Debris Disks
\label{tab:targets}}
\tablehead{
\colhead{Target Name} &
\colhead{Comets?} &
\colhead{SpT} &
\colhead{Age [Myr]} &
\colhead{RA [J2000]} &
\colhead{DEC [J2000]} &
\colhead{TESS Sectors} &
\colhead{Ref.}
}
\startdata
RZ Psc & Y & K0V & 30--50 & 01 09 42.05 & +27 57 01.91 & 17,54,84 & 1\\
\hline
BD+20 307 & N & G0 & 1000 & 01 54 50.34 & +21 18 22.46 & 17,42,43,70,71 & 2\\
\hline
HD 15407 & N & F5V & 80 & 02 30 50.65 & +55 32 54.25 & 18,58,85 & 3\\
\hline
V488 Per & N & K0 & 80 & 03 28 18.68 & +48 39 48.19 & 18,58,86 & 4\\
\hline
HD 23514 & N & F5V & 100 & 03 46 38.39 & +22 55 11.19 & 42,43,44,70,71 & 5\\
\hline
Cl*NGC2422PMS1121 & N & F9 & 100 & 07 35 42.69 & -14 50 42.24 & 7,34,61,88 & 6\\
\hline
[GBR2007]ID8 & N & G6-G7 & 35 & 08 09 02.50 & -48 58 17.28 & 7,9,34,36,61,62,89 & 7\\
\hline
TYC 8241-2652-1 & N & K3IV & 10 & 12 09 02.25 & -51 20 40.98 & 10,37,64,99,100 & 8\\
\hline
HD 113766 & N & F3/5V & 10 & 13 06 35.83 & -46 02 02.01 & 11,37,64,101,102 & 3\\
\hline
HD 145263 & N & F2V & 10 & 16 10 55.10 & -25 31 21.66 & 91 & 9\\
\hline
HD 166191 & N & F3/5V & 10 & 18 10 30.33 & -23 34 00.26 & 91,92 & 3\\
\hline
TYC 4515-485-1 & N & - & 120 & 05 04 07.19 & +77 58 57.44 & \paddedstack{19,25,26,52,53,59,\\60,73,79,86} & 10\\
\hline
TYC 5940-1510-1 & N & - & 120 & 06 05 13.59 & -19 13 08.33 & 6,33,87,98 & 10\\
\hline
TYC 8105-370-1 & N & - & 120 & 06 11 03.54 & -47 11 29.43 & \paddedstack{5,6,7,32,33,34,61,\\87,88,98} & 10\\
\hline
TYC 4946-1106-1 & N & - & 120 & 12 13 34.16 & -05 35 43.43 & 46,91 & 10\\
\hline
TYC 4209-1322-1 & N & G1V & 275 & 18 17 03.90 & +64 33 54.99 & \paddedstack{15,16,17,18,19,20,\\22,23,24,25,26,40,\\47,48,49,50,52,53,54,\\55,56,57,58,74,75,76,\\77,78,79,80,81,83,84} & 10\\
\hline
TYC 4479-3-1 & N & G6V & 5000 & 23 52 50.59 & +67 30 37.64 & 17,18,24,25,58,78,85 & 10\\
\hline
WISE J045959.96-084136.7 & Y & - & 100--400 & 04 59 59.99 & -08 41 36.44 & 5,32,98 & 11\\
\hline
ALLWISE J092521.90-673224.8 & N & K4.5V & 85 & 09 25 21.97 & -67 32 25.06 & \paddedstack{9,10,11,36,37,38,\\63,64,65,90} & 12\\
\hline
TYC 8830-410-1 & Y & G9V & 600 & 23 01 12.63 & -58 58 21.74 & \paddedstack{1,28,68,95,102,\\103,104} & 13\\
\hline
2MASS J06091701-1508085 & N & G9V & $>100$ & 06 09 17.01 & -15 08 08.58 & 33,87 & 14\\
\hline
2MASS J07120655-4752423 & N & K3.5V & 250 & 07 12 06.54 & -47 52 42.36 & \paddedstack{6,7,8,33,34,35,\\61,62,87,88,89} & 14\\
\hline
ALLWISE J104416.70-451613.9 & N & K0.5V & 5500 & 10 44 16.79 & -45 16 14.35 & 9,10,36,63,90,100 & 14\\
\hline
HD 172555 & N & A7V & 12--20 & 18 45 26.90 & -64 52 16.53 & \paddedstack{66,93,94,101,\\102,103,104} & 15\\
\hline
Eta Crv & N & F2V & 1000 & 12 32 04.22 & -16 11 45.61 & 10,37,63,90,101 & 16\\
\enddata
\tablecomments{Extreme debris disks analyzed in this study labeled by their simbad ID. Data is available at DOI: 10.17909/sedq-sq32. [1] \cite{su:2023},[2] \cite{song2005}, [3] \cite{Oudmaijer1992}, [4] \cite{zuckerman2012}, [5] \cite{rhee2008},[6] \cite{Gorlova2004}, [7] \cite{gorlova2007}, [8] \cite{melis2012},[9] \cite{Mannings1998}, [10] \cite{moor:2021}, [11] \cite{Tajiri2020}, [12] \cite{higashiio2022}, [13] \cite{melis:2021}, [14] \cite{moor2024}, [15] \cite{Lisse2009}, [16] \cite{lisse2012}}
\end{deluxetable}

\subsection{J045959}
\label{sec:J045959}

\begin{figure*}
    \centering
    \includegraphics[width=1\linewidth]{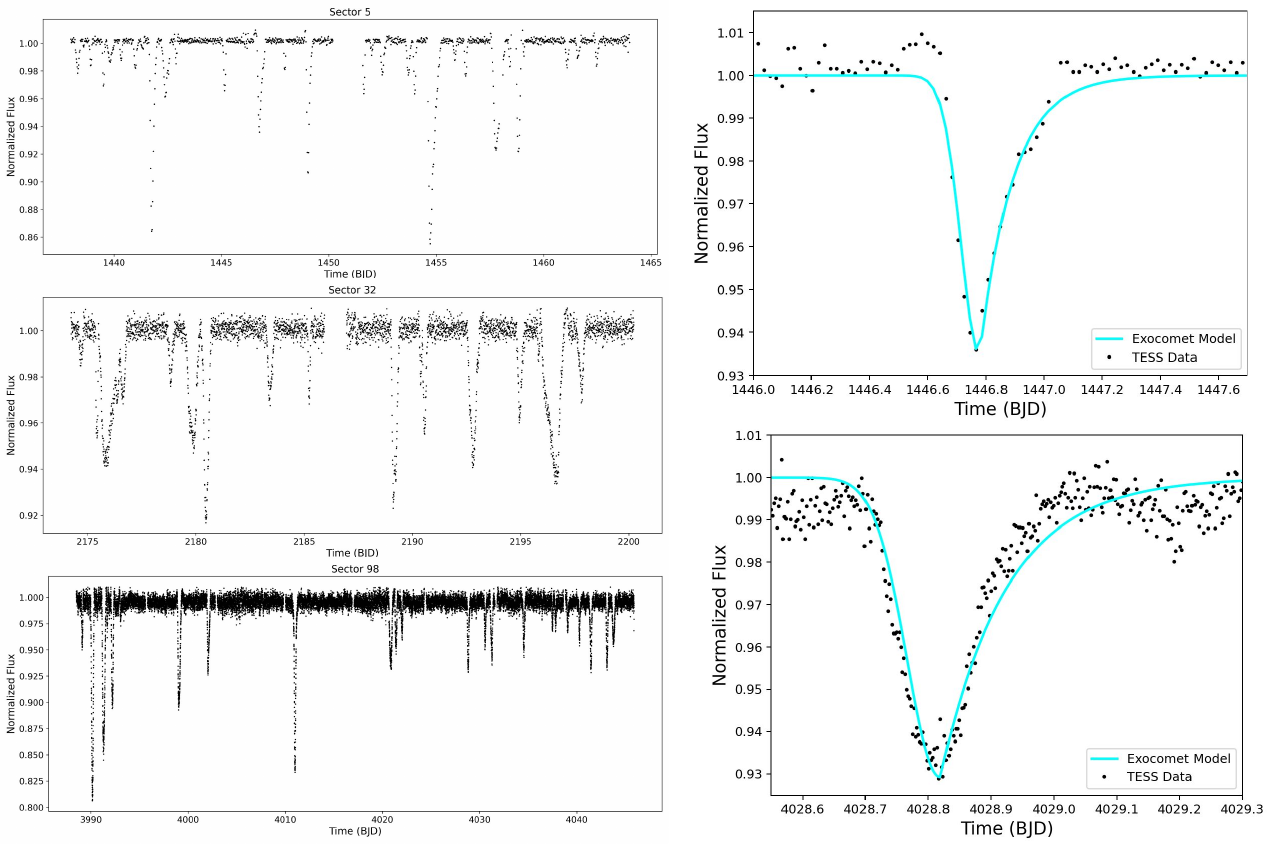}
    \caption{\textit{Left Column:} Quick-Look Pipeline (QLP; \cite{QLP2020}) generated light curves of TESS Sectors 5, 32, and 98 for J045959. Stellar variability has been subtracted using the GP architecture in \cite{wainer2026} (see Appendix \ref{subsec:GP}). \textit{Right Column:} Examples of exocomet transits modeled in J045959. Both exocomets demonstrate the characteristic 'shark fin' morphology with a steep ingress and exponential decay back to baseline in egress. The top panel shows an increase in flux right before ingress, which may be the result of incomplete subtraction of stellar variability or forward scattering of dust in the coma (See Section \ref{subsec:modelcomplex} for more details). The exocomet model, over-plotted in cyan, describes both events well.}
    \label{fig:J045959_lcs}
\end{figure*}

J045959 (TIC 43488669) was observed by TESS from November 15 2018 07:47:48 UTC - December 11 2018 21:35:39 UTC (Sector 5), March 19 2020 14:21:20 UTC - April 15 2020 08:57:19 UTC (Sector 32), and November 8 2025 23:49:20 UTC - January 5 2026 09:33:18 UTC (Sector 98). Sector 98 was an extended sector, observing for 55.94~days compared to the typical $\sim$ 26 day TESS sector length. Combining these sectors, the total on-target science time available is 106.18~days. The integration cadence varies between sectors with 30~min in Sector 5, 10~min in Sector 32, and 200~s in Sector 98. Figure \ref{fig:J045959_lcs} shows the light curves generated for all three sectors of available data along with examples of individual exocomet transits. 

\subsection{TYC-8830}
\label{sec:TYC8830}

\begin{figure*}
    \centering
    \includegraphics[width=1\linewidth]{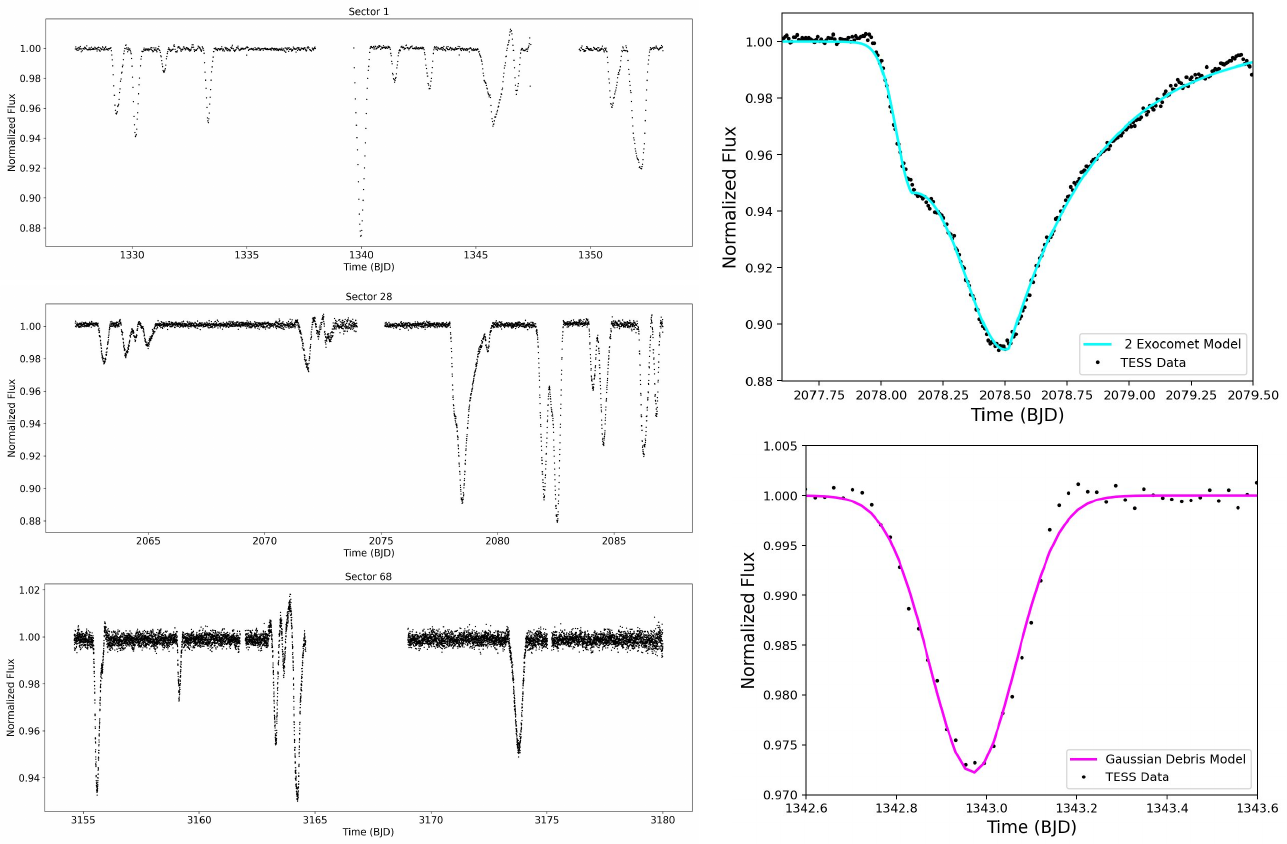}
    \caption{\textit{Left Column:} QLP generated light curves of TESS Sectors 1, 28, and 68 for TYC-8830. Stellar variability has been subtracted using the GP architecture of \cite{wainer2026} (Appendix \ref{subsec:GP}). \textit{Right Column:} The top panel shows an example of a multi-component exocomet transit modeled in TYC-8830. The transit shows the typical asymmetric transit morphology. The bottom panel shows a short duration, shallow, Gaussian transit observed in TYC-8830 that may be the result of an exocomet, dust dipper, or other transiting debris (see Section \ref{subsec:cometsvdust}).}
    \label{fig:TYC8830_lcs}
\end{figure*}

TYC-8830 (TIC 220496487) was observed by TESS in Sectors 1, 28, 68, 95, 102, 103, and 104. Unfortunately, Sectors 95, 102, 103, and 104 suffer from substantial systematic issues caused by scattered light at the beginning and end of orbits due to the rolled position of the spacecraft at these times \citep{tess_dr_sector95,tess_dr_sector102,tess_dr_sector103, tess_dr_sector104}. Additionally, the QLP light curves for these sectors do not include uncertainties. Given these issues, we exclude these sectors from our analysis, and proceed with only Sectors 1, 28, and 68.  Observations for these sectors occurred between July 25 2018 19:00:27 UTC - August 22 2018 16:14:51 UTC (Sector 1), July 31 2020 08:15:15 UTC - August 25 2020 14:17:14 UTC (Sector 28), and July 29 2023 02:30:32 UTC - August 25 2023 15:16:31 UTC (Sector 68) for a total on-target science time of 78.86~days. Again, the integration cadence varies between sectors with 30~min in Sector 1, 10~min in Sector 28, and 200~s in Sector 68.  Light curves for all three sectors of data, as well as individual transits are shown in Figure \ref{fig:TYC8830_lcs}.

\section{Results and Analysis}
\label{sec:analysis}

We present an analysis of the exocomets in both the J045959 and TYC-8830 systems. These detections double the number of transiting exocomet systems known, allowing for comparisons of exocomet size distributions across systems (see Section \ref{subsec:radius} for details on the exocomet radius calculation).

\subsection{Exocomet Identification}

Exocomets have an identifiable asymmetric transit with a shape often described as a ``shark fin" \citep{kalman:2024}. Specifically, they display a sharp ingress caused by optically thick dust transiting the star, and a slow exponential decay back to baseline during the egress due to the comet tail gradually transitioning from optically thick to thin \citep{Lecavelieretal:1999, Kennedy:2019}. Candidates were identified by visual inspection of normalized QLP light curves for asymmetric transits. To ensure the transits are astrophysical rather than an instrumental or reduction artifact, light curves were compared to reference stars with similar magnitudes that were observed in the same TESS sector on the same pixel as the candidate star. If a transit-like feature appeared at the same time in the reference star as the candidate, we marked the transit as a false positive. This process removed one candidate, HD 172555 (which is known to have FEBs from spectroscopic analysis \citep{Kiefer2014}), from our analysis as it contained only false positive transits that also appeared in three reference stars (TIC 464375439, TIC 464407479, and TIC 464420341) that are 22.47", 24.41", and 23.69" from HD 172555, respectively.  

Strong stellar variability is often present in light curves of extreme debris disk systems \citep{Tajiri2020, gibson2025}, which complicates model fitting of exocomet absorption depths and morphologies. Once candidates were confirmed as real, we masked them out of the data and used the Gaussian Process (GP) architecture from \cite{wainer2026} to model the stellar variability before further analyzing the comet transits (see Appendix Section \ref{subsec:GP} and Figures \ref{fig:wiseGPcomp} and \ref{fig:tycGPcomp} for further details). 

In the J045959 system we visually identified 76 exocomet transits and in TYC-8830 we identified 32 transit events, containing a combination of exocomets and other collisional debris. This implies a transit rate of 0.71 transits day$^{-1}$ for J045959, the highest rate detected from any exocomet system thus far. TYC-8830 demonstrates a total rate of 0.4 transits day$^{-1}$, the same as is observed in RZ Psc \citep{gibson2025}. Our observed transits have absorption depths ranging from $\sim$ 1-17\%. This is consistent with the observed range of absorption depths from RZ Psc, but corresponds to different physical radii due to differences in spectral type. RZ Psc is a K0V star \citep{su:2023} and TYC-8830 is a G9V star \citep{melis:2021}. The small difference in spectral type yields exocomet detections of similar radii; both systems have a measured size distribution between 1--7 km. J045959 does not have a measured spectral type, but we infer it to be a K6V due to its respective modeled log(g) (4.77$\pm$0.09), temperature (5190$\pm$120 K), and stellar radius (0.64$\pm$0.04~$M_\odot$) in the TICv8 \citep{stassun:2018}. The 22\% smaller radii of K6V than K0V stars enables detection of 48\% smaller absorption depths; here we find a size distribution ranging from $\sim$0.1--6~km (Equations \ref{eqn:radieq1}--\ref{eqn:radeq3}, see Appendix Section \ref{subsec:radius}).

\subsection{Exocomet Modeling}
In this paper we assume the functional form of an exocomet transit suggested by \cite{zieba:2019} and implemented by \cite{gibson2025} and \cite{lecavelier:2022}. The ingress is assumed to be a 1D Gaussian function modeled with \textit{astropy.modeling.models.Gaussian1D} and the egress is assumed to be an exponential decay function, as described in Equation \ref{eqn:cometmodel}:

\begin{equation}
\label{eqn:cometmodel}
F(t) = \left\{
\begin{array}{ll}
1 + G(t) & t < t_c \\[4pt]
1 - A \times b^{-c\,(t-t_c)} & t \ge t_c 
\end{array}
\right.\,.
\end{equation}

$G(t)$ is the 1D Gaussian, $A$ is the amplitude, and t$_{c}$ is the mean transit time. The remaining variables $b$ and $c$ represent the base of the exponential function controlling the egress and the exponent controlling the egress steepness, respectively, and $F(t)$ is the model flux. Transits with multiple overlapping comets, henceforth \textit{multi-component transits}, are modeled as a summation of Equation \ref{eqn:cometmodel}. Multi-component transits are identified by the presence of secondary flux minima between the start and stop times of a primary event \citep{gibson2025}.

\subsection{Comets or Dust?}
\label{subsec:cometsvdust}
The same collisional environment that perturbs exocomet orbits into the inner planetary region presumably also produces the dust disks and clouds theorized to be responsible for the dimming events seen in `dipper' stars \citep{su:2019,su:2020,su:2022,tzanidakis2023, tzanidakis:2025}. Indeed, both J045959 and TYC-8830 were noted as dipper stars due to their dimming events in TESS, and we have identified exocomet transits as the cause for some of these dimming events \citep{Tajiri2020,melis:2021}. Dipper events exhibit a wide range of transit light curve morphologies, depths, and timescales (e.g. \citealt{capistrant:2022, cody2025, tzanidakis:2025}), while transiting exocomets are generally associated with right-skewed transit morphologies, shallow ($<$20\% for K--AV star) depths, and sub-day timescales (e.g. \citealt{zieba:2019,lecavelier:2022,norazman:2025,gibson2025}). While in some systems like J045959, RZ Psc, and $\beta$ Pictoris, the morphology (and therefore astrophysical nature) of observed transits can be clearly categorized as comets from visual inspection, TYC-8830 hosts transits characteristic of \textit{both} asymmetric exocomets and Gaussian dippers (as seen in the right column panels of Figure \ref{fig:TYC8830_lcs}). 

It is unclear whether the shallow, symmetric, and short dips are dipper or exocomet transits in TYC-8830. Their ADs are $\le$ 10\% and their transit duration is only a few hours. Additionally, models motivated by Solar System comet morphologies have hypothesized that exocomet light curves can display Gaussian transits that look quite similar to the events in TYC-8830. For example, \cite{kalman:2024} created synthetic exocomet light curves to investigate how the morphology changes as a function of composition, grain size, and comet tail structure. They model three exocomet tail morphologies based on solar system observations. The traditional comet tail, which most Solar System comets demonstrate, produces the characteristic shark-fin shape. But, wide fan-like tails (as seen in Comet 29P/Schwassmann–Wachmann; \cite{trigorodriguez2008}) and comets without a tail (like Comet 17P/Holmes; \cite{trigorodriguez2008,moreno2008a}) both produce Gaussian transits with the shallower ADs and shorter transit durations observed in TYC-8830. Given this degeneracy in dipper and exocomet morphology, we cannot definitively determine whether or not these events are exocomets, dust dippers, disintegrating rocks, or some other type of transiting debris. 

To characterize the rate of exocomet transits in TYC-8830, we use the observed morphologies to determine the nature of each event (confirmed exocomet or undetermined transiting debris). We use Akaike’s Information Criterion (AIC) to make this determination statistically. AIC measures the relative quality of fit between two different models, favoring the model with the lower AIC number \citep{AIC1974}. To discriminate whether each transit is more likely to be an exocomet or other debris, we fit both an asymmetric exocomet model and a Gaussian model to the transit. We then take the difference in AIC values between the model, which accounts for the different number of parameters between models. If $\Delta AIC >0$, then the exocomet model is favored, if $\Delta AIC<0$, then the Gaussian model is favored. After applying this test to break degeneracies between confirmed exocomets and other debris in TYC-8830, we determined that 3 transit events are unambiguously exocomets while the remaining 29 events cannot be confirmed as anything more specific than transiting debris. Out of these 29 events, one visually appeared as an asymmetric exocomet but the AIC could not make this determination robustly. This corresponds to a rate of 0.03 confirmed comets day$^{-1}$ and 0.4 transit events day$^{-1}$.

\subsection{Exocomet Size Distributions}
\begin{figure}
    \centering
    \includegraphics[width=1\linewidth]{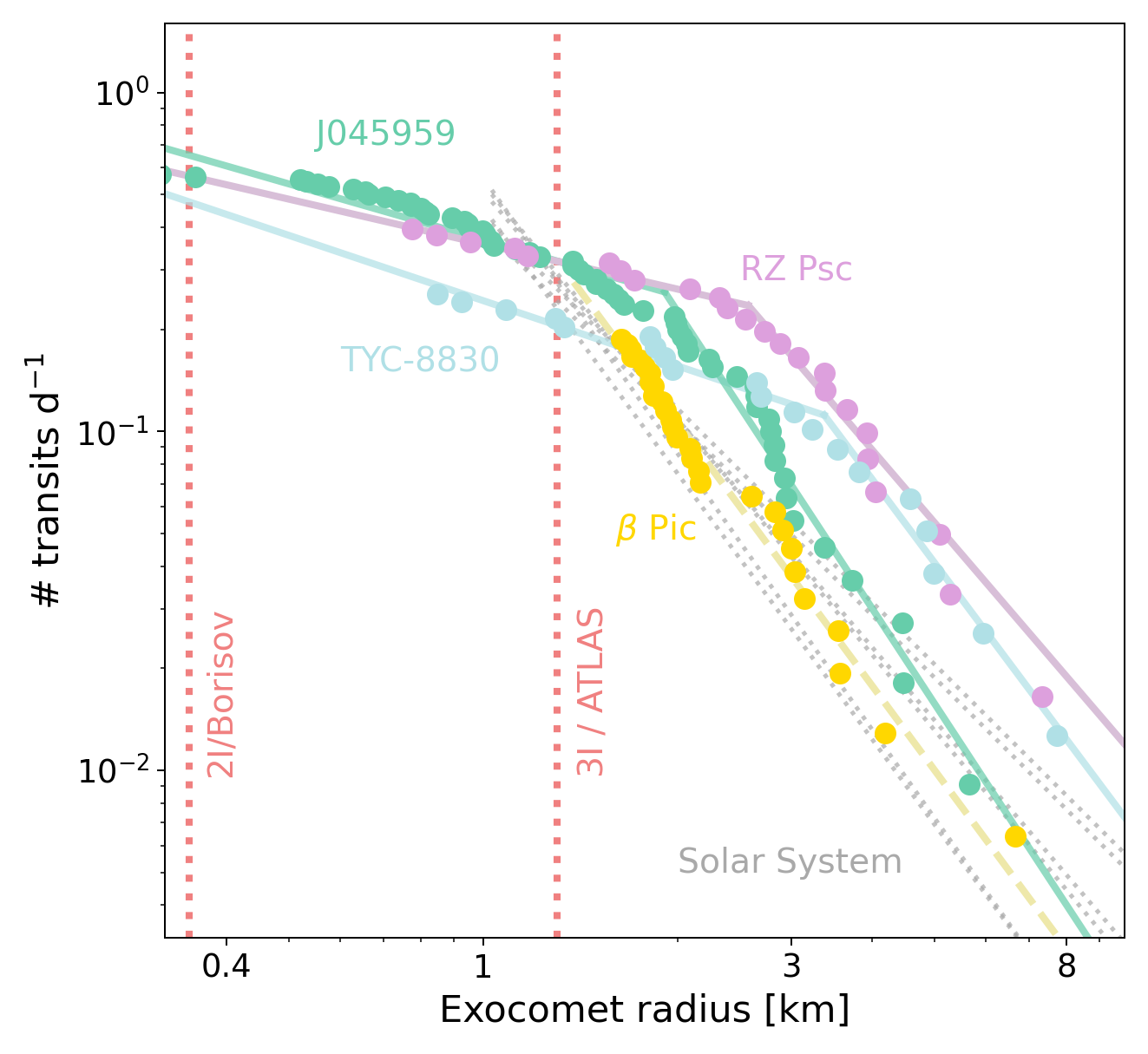}
    \caption{Size distributions for J045959 and TYC-8830, plotted with the other transiting exocomet systems, the solar system, 3I/ATLAS, and 2I/Borisov (1I/Oumuamua's estimated radius is smaller than our x-axis lower limit). For J045959 we report a broken power law index of $\gamma_{R<break}= 0.12\pm0.52 $ below the break point at 1.88 km and $\gamma_{R>break} = 4.68\pm2.42 $ above the break point. For TYC-8830 we report a power-law index of $\gamma_{R<break}=0.28\pm1.98$ below the break point of 3.37 km and $\gamma_{R>break}=4.1\pm6.12$ above the break point. The distribution for TYC-8830 contains both exocomets and other indeterminate transiting debris.}
    \label{fig:sizedist}
\end{figure}

Using equations \ref{eqn:radieq1}-- \ref{eqn:radeq3} in Section \ref{subsec:radius} (which are also equations B1--B3 from \cite{gibson2025}), we convert the modeled absorption depth and transit duration of each exocomet to a physical radius. We use stellar masses and radii from the TICv8 \citep{Stassun:2019} and assume the mass loss rate measured for RZ Psc \citep{su:2023} in Equation \ref{eqn:radeq3} holds for these systems due to their presumably similar collisional environments as EDDs. J045959's exocomets range in radius from 0.1 km-5.6 km. The three TESS sectors contain enough exocomets to construct a cumulative size distribution which we show in Figure \ref{fig:sizedist}, as compared to the previously detected exocomet systems and our own solar system. The ambiguous nature of the TYC-8830 transits prevents an exocomet size distribution from being constructed, but we construct a cumulative size distribution of all transiting debris in the system using the upper occurrence rate calculated in Section \ref{subsec:cometsvdust}.

The size distribution of J045959 is well fit by a broken power law with a turnover point at $\sim$1.88 km, as shown in Figure \ref{fig:sizedist}. We fit one power-law on either side of the turnover point, both of the form

\begin{equation}
    C=A\times R^{-\alpha},
\end{equation}

where C is the cumulative number of comets, R is the exocomet radius, A is a normalization factor, and $\alpha$ is the power-law index. We then convert $\alpha$ to $\gamma$ via

\begin{equation}
    \gamma=2\alpha -1 .
\end{equation}
We report a power-law index of $\gamma_{R<break}= 0.12\pm0.52$ below the break point and $\gamma_{R>break} = 4.68\pm2.42$ above the break point. We perform the fit and obtain the power-law indices using the nonlinear least-squares model optimization implemented with \texttt{scipy.optimize.curve\_fit}. We similarly fit a broken power law to the comets and other transiting debris in the TYC-8830 system with a turnover point at $\sim$3.37 km. We report a power-law index of $\gamma_{R<break}=0.28\pm1.98$ below the break point and $\gamma_{R>break}=4.1\pm6.12$ above the break point. 

\section{Discussion}
\label{sec:disc}
\subsection{Size Distribution Comparison}
\label{subsec:sizedistcomp}

The formation of planetesimals is poorly understood with several growth barriers between them and mm dust \citep{guttler2010,blum2008growth,weidenschilling1977aerodynamics,birnstiel2012}. Direct gravitational collapse into planetesimal forming over-densities, specifically through the streaming instability (SI), is currently the favored theory \citep{youdin2005streaming, johansen2007protoplanetary}. The conditions required for SI to form planetesimals is complicated and contentious, but observations of planetesimal size distributions around other stars may help place constraints on this process. 

Comparison of the cumulative size distributions for solar system comet progenitors, exocomets in the $\beta$ Pic, RZ Psc, J045959, and TYC-8830 systems, and interstellar objects 3I/ATLAS, and 2I/Borisov shows both significant overlap and higher rates in the EDDs (Figure \ref{fig:sizedist}). These size distributions cover a range of host star stellar types from A6V ($\beta$ Pic), G2V (Sol), G9-K0V (RZ Psc, TYC-8830), to K6V (J045959). Rz Psc and J045959's size distributions both follow a broken power law with similar break points, 2.5 km and 1.88 km, respectively. The transiting debris in TYC-8830 similarly follows a broken power law with a break at 3.37 km. As an A-type star $\beta$ Pictoris is insensitive to detection of small exocomets, but the recovered exocomets suggest that the size distribution follows a single power law with index $\gamma = 3.6 \pm0.8$ \citep{lecavelier:2022}. Our measured $\gamma_{R>break}$ values of 4.7$\pm$2.4 and 4.1$\pm$6.1 for J045959 and TYC-8830 are consistent with a wide range of collisional environments due to large measurement uncertainties. Theory predicts collisional cascades of loose rubble piles result in 3.0$<\gamma<$3.3, while those dominated by solid body collisions result in 3.6$<\gamma<$4 \citep{Dohnanyi:1969, Pan:2005, Pan:2012}. Our central values would suggest solid-body collisions if future observations reduce the uncertainties.

Size distributions for the Solar System's minor bodies vary by population, and Near-Earth Objects (NEOs) are perhaps the best analog for exocomets given their closer perihelion orbital distance than other populations. NEOs have measured\footnote{\url{https://ssd.jpl.nasa.gov/tools/sbdb_query.html}} radii between 0.0415 km -- 18.8 km. Comets within this broader NEO population have radii measured between 0.6 km -- 13 km. The exocomets and other debris we detect in J045959 and TYC-8830 have radii comparable to lower limits of NEO comets in our Solar System but do not reach comparable upper limits.

The Solar System is significantly older than either system explored in this study: $\sim$4 Gyr compared to $<$ 1 Gyr for J045959 and TYC-8830. Modifications to the original \cite{Dohnanyi:1969} work have indicated that $r_{break}$ of low material strength rubble piles (a realistic assumption for many minor bodies) increases in size over time \citep{Pan:2005}. This hypothesis offers a possible explanation for the differences in $r_{break}$ between systems. J045959 has age estimates between 100-400 Myrs with a break point at 1.88 km, and TYC-8830 is estimated to be 600 Myrs with a break point at 3.37 km. RZ Psc, however, has an estimated age between 30-50 Myr and a break point larger than J045959 at 2.5 km \citep{su:2023, gibson2025}. It is possible this difference is due to an observational bias; RZ Psc has a larger stellar radius, making detection of smaller exocomets more challenging. This difference may also originate from poor stellar age constraints, and future studies providing ages for exocomet host stars may make the age dependence of collisional cascades more reliable.

Currently, there are three known interstellar objects that have entered our solar system: 1I/Oumuamua,  2I/Borisov and 3I/ATLAS \citep{williams2017, borisov2019,Denneau2025}. 1I/Oumuamua was inactive \citep{Meech2017,Ye2017,Jewitt2017,Trilling2018} while 2I/Borisov \citep{Jewitt2019b,Fitzsimmons2019,Ye2019} and 3I/ATLAS \citep{Opitom2025,Seligman:2025,Kareta2025,Frincke2025} displayed cometary activity throughout their trajectories. There have been several mechanisms proposed to eject planetesimals into the galaxy in the form of interstellar objects primarily motivated by the presence or lack thereof of cometary activity. Examples are dynamical scattering by a giant planet \citep{Trilling2017,Laughlin2017,Raymond2020, Monk2026} or gravitational unbinding following post-main-sequence mass loss \citep{Levine2023}. 3I/ATLAS has an estimated radius of $1.3 \pm0.2$ km \citep{hui2026,jewitt2025} while 1I/Oumuamua and 2I/Borisov both have estimated radii of $\leq0.5$ km \citep{Jewitt:2017, Jewitt:2020, jewitt2023}. These radii are comparable to the largest and smallest exocomets found in both J045959 and RZ Psc. While the estimated radii of interstellar objects currently seem consistent with exocomets (given the assumptions used in modeling exocomet radii, see Appendix Section \ref{subsec:radius}), more ISO detections are required to construct a size distribution and compare to exocomet systems to determine their nature and origin.

\subsection{Orbital Distribution of Exocomets in J045959}

\begin{figure}
    \centering
    \includegraphics[width=1\linewidth]{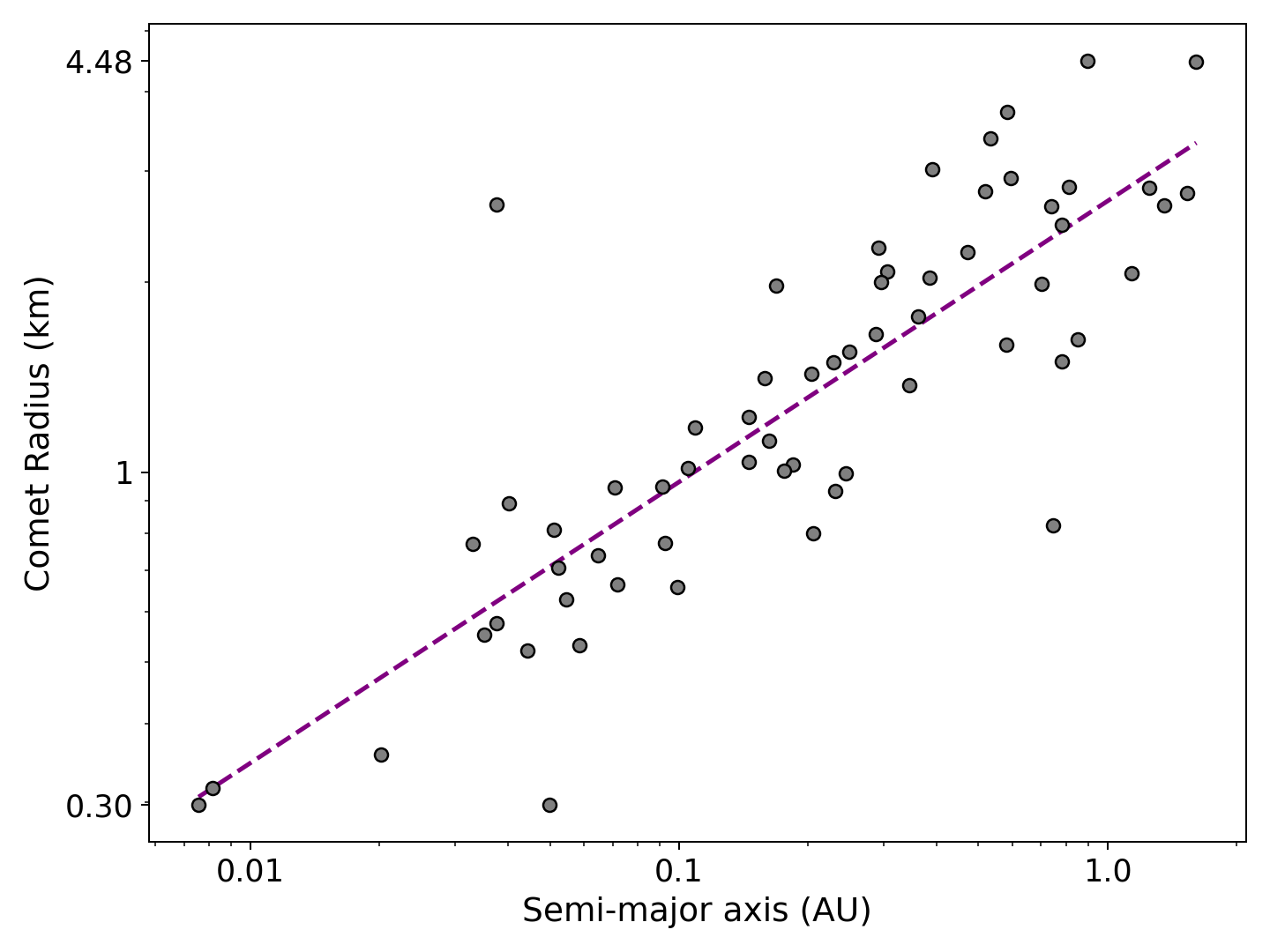}
    \caption{Exocomets in J045959 plotted as a function of comet radius and semi-major axis. Comet radius appears to increase as semi-major axis increases. The purple dashed line is our best-fit power law to the data from \texttt{scipy.optimize.curve\_fit}, which yields a power law index of $\gamma=-0.11 \pm 0.58$.}
    \label{fig:smavradius}
\end{figure}

The exocomets in J045959 are abundant enough to analyze their orbital distribution. Figure \ref{fig:smavradius} shows the semi-major axis of the comets, as inferred by our model using Equation \ref{eqn:sma}, as a function of their radius. As semi-major axis increases, so does comet radius. This relationship, given the assumptions in Eqns. \ref{eqn:radieq1}--\ref{eqn:radeq3}, is well fit by a power law with an index of $\gamma=-0.11 \pm 0.58$. We perform a two-sample Anderson-Darling test with \texttt{scipy.stats.anderson\_ksamp} to evaluate whether the small and large radii exocomets originate from the same underlying distribution (i.e., do they originate from the same dynamical and collisional processes, or were they sculpted and perturbed through different mechanisms). We separate our two samples at the median semi-major axis $\sim$0.2 AU and exclude events below the detection completeness limit to minimize selection effects. Our test produces a p-value$\leq$0.001, indicating that there is less than a 0.1\% chance that the small and large radii exocomets originate from the same distribution. 
 
Next, we measure separate occurrence rates for the 26 and 23 comets with AD$\geq$0.02 observed in the first two sectors (i.e. 5 and 32) and last sector (i.e. 98) of the J045959 light curves given the five years elapsed between the end of Sector 32 and the start of Sector 98, where AD=0.02 is the most conservative completeness limit across all three sectors. Simulated radius samples of 26 and 23 exocomet are then sampled from our broken power-law fit to the cumulative occurrence rate for 10,000 Monte Carlo trials. In each trial, cumulative occurrence rates are measured in both simulated samples and the mean rates at radii above the power-law break are compared to determine how often random draws result in the observed difference between the two time periods. We report no observed difference in rate, and that random draws from the same distribution reproduce the observed difference 50\% of the time. We then artificially increase the rate for the second simulated distribution to identify the smallest difference in rate that would be detectable given the observed number of events. These iterative rate increases at 0.1$\times$ resolution show a 2.3$\times$ difference is detectable given a 5\% false positive threshold and 3.8$\times$ given a 99.7\% threshold.

Further characterization of J045959's exocomet orbital distribution is left to future study, but the existence of different planetesimal distributions would not be surprising. In our own Solar System, Kuiper Belt objects (KBOs) fall into either the 'dynamically cold' or 'dynamically hot' families, differentiated by their inclinations and eccentricity. A more apt comparison given the close perihelion orbits of exocomets may be NEOs and asteroids. Solar System asteroids appear clustered into different dynamical families with the exact number differing between studies \citep{cellino2010,nesvorny2015,nesvorny2024}. Different families are believed to result from the collisional disruption of a larger parent body, identifiable through clusters of asteroids with similar orbital elements \citep{cellino2010}. Different dynamical families of exocomets have also been identified in $\beta$ Pictoris from it's optical spectra \citep{Kiefer:2014}. Further study of the orbital distribution of exocomets in J045959 may reveal clues about the minor body formation and dynamical evolution in this system, as has been done for our Solar System and the $\beta$ Pictoris exocomet system \citep{Torres2026}, which could have implications for the delivery of water, organics, and volatiles to the terrestrial planet region.


We interpret the most likely cause of the semi-major axis and radius dependence shown in Figure \ref{fig:smavradius} to be a line-of-sight effect when observing swarms of small comets. It is possible that each individual comet with an approximate size is comprised of multiple transiting exocomets all contributing to the absorption. To estimate the fidelity of this effect, we estimate the volume of a torus encapsulating potentially contributing exocomets, $V_{Tor}$ as:
\begin{equation}\label{eq:torusradius}
    V_{Tor}\simeq 2 \pi^2 \,a \, R_\textrm{eff}^2\,.
\end{equation}
In Equation \ref{eq:torusradius}, $R_\textrm{eff}$ is the effective radius at that semimajor axis for which a transiting exocomet eclipses the observer. Assuming that $R_\textrm{eff}$ is independent of the semimajor axis, then the torus volume is $\sim10^2$ times larger for the exocomets at 1 au compared to those at 0.01. In addition to this, there is a modulation of $R_\textrm{eff}$ as a function of the period which will also change the relative volume. Therefore, if we assumed an isotropic spatial number density of exocomets, the surface area of eclipsing exocomets should increase with semi-major axis as seen in Figure \ref{fig:smavradius}.

\subsection{Model Complexities}
\label{subsec:modelcomplex}

Our work has significantly raised the total number of individually detected exocomets from 54 to 133, revealing a broad range of morphologies yet to be worked into the standard ``shark-fin" model. Several exocomets in our sample demonstrate an increase in flux before the transit ingress that does not by-eye appear to correspond to exocomets of specific sizes. Fig. \ref{fig:J045959_lcs} shows 2 exocomet models for J045959, both of which have comparable absorption depths of $\sim7\%$. Yet, the exocomet in top panel (from Sector 5) demonstrates a $\sim1\%$ increase in flux before onset while the comet in the bottom panel (Sector 98) does not. Indeed, all exocomets that demonstrate this flux increase across \textit{both} systems do so at the $\sim1\%$ level. If the flux increases are real, they are best explained as the result of forward scattering of starlight hitting the coma's dust. \cite{kalman:2024} created exocomet models that include forward scattering as a function of composition which replicate the flux increase seen in our observations. This affect is less pronounced in the models than in our observations, but is also shown to be composition and grain size dependent, providing a possible explanation for why only some comets display this feature. 

Some transits exhibit a 'reverse shark fin' shape with the opposite asymmetry of a typical exocomet: the ingress experiences a gradual decay to minima, and then a sharp increase in flux back to baseline (Appendix Figure \ref{fig:extransits}. The origin of transits with this morphology is unclear, so these events are excluded from our analysis.

\subsection{Occurrence Rate of Exocomets}

With only four systems of transiting exocomets detected thus far, and limited searches conducted, the true occurrence rate of transiting exocomets is unclear. Indeed, there are several factors that likely contribute to the detectability of transiting exocomets such as coma and comet tail size, mass-loss rate, dynamical history of the system, collisional activity, age, and orientation of the system's ecliptic plane relative to Earth. Extreme debris disk hosts lend themselves to the detection of transiting exocomets since they are, by definition, young, collisionally and dynamically active systems with high mass-loss rates \citep{su:2023}. To estimate the occurrence rate of extreme debris disks with at least one exocomet transit, we calculate the binomial proportion confidence interval for our sample. This confidence interval estimates the probability of a true success based on the number of observed successes (i.e., the number of EDD systems observed to have transits) compared to the number of trails (the number of EDD systems searched). We assume a binomial confidence interval for $K$ successes in $N$ systems and calculate an occurrence rate of $12^{+8.0}_{-5.08}\%$ for extreme debris disk systems. Assuming a disk fraction of unity, our measured occurrence rate approximates the geometric transit probability for the sample given the observed transit durations and orbital distances. As a result, our occurrence rate and transit durations test the validity of simple relationships between transit duration, impact parameter, and velocity in dynamical modeling of exocomet systems \citep{heller:2024}.

We additionally adapt the exocomet yield code from Appendix C of \citet{gibson2025} for the TESS precision vs brightness curve to assess whether we would have expected to observe exocomets in an extreme debris disk survey of 25 targets. Briefly summarizing, the code multiplies the disk fraction, transit geometry fraction, observing time per target, and number of events d$^{-1}$ predicted by a broken power law cumulative occurrence rate to exceed a given detection threshold. The total predicted yield is then computed by summing over the fractional predictions of the individual targets. We assume the precision vs brightness curve for 10 minute exposures, a detection threshold of 3$\sigma$ and 30\% uncertainty in the cumulative frequency distribution based on the difference between the RZ Psc and J045959 rates. The disk fraction is set to one given the known EDD status of our targets. Our assumptions predict 21$\pm$6 individual exocomet detections in our sample, supporting the expectation of detecting $\sim$dozens of exocomets. In turn, the EDD sample validates and calibrates exocomet yields predicted by our code in the larger TESS dataset.

\section{Conclusions}\label{sec:conclusion}

We present the discovery and analysis of two new systems of transiting exocomets from a survey of extreme debris disk stars observed by TESS.

\begin{enumerate}

    \item We identify 76 transiting exocomets in J045959, 3 transiting exocomets in TYC-8830, and 29 ambiguous transiting debris events in TYC-8830. This suggests a transit rate of 0.71 comets day$^{-1}$ for J045959, the highest rate detected for an exocomet system thus far. TYC-8830 has an exocomet transit rate of 0.038 comets day$^{-1}$, and a total rate of 0.4 debris transits day $^{-1}$.

    \item Both J045959 and TYC-8830 are well fit by a broken power law with indices consistent with the classical model for collisional cascades. Section \ref{sec:analysis} presents the size distribution for the two systems. Assuming the mass-loss rate measured for RZ Psc, we calculate that the comets in J045959 range in radius from $\sim$0.1-5.6 km. Section \ref{subsec:sizedistcomp} draws comparisons to the populations in RZ Psc, $\beta$ Pictoris and the solar system.

    \item In Section \ref{sec:disc} we investigate the orbital distribution of exocomets in J045959. We find that small radii comets preferentially orbit $>0.2$ AU from the star, and that comet radius increases with semi-major axis. This relationship is well fit  with a power law index $\gamma=-0.11\pm0.58$. We interpret this to likely be a line-of-effect from observing swarms of small exocomets. 
    
\end{enumerate}

Transiting exocomet surveys are a burgeoning area of study in astrophysics. As exocomet detection techniques improve, we may be able to determine how exocomet size distributions vary with stellar spectral type and age. These measurements could reveal the diversity of planetesimals across the Galaxy, their collisional states, and the timescales over which they are dynamically stirred. Further photometric observations of extreme debris disk systems are needed to determine the occurrence rate of exocomets and their properties. Current and future telescopes such as TESS, Roman, and the Argus Array enable the quantity of data necessary to make these measurements through photometric surveys and targeted observing proposals. In planet formation, the transition from pebbles to km-sized planetesimals like comets remains poorly constrained. By increasing the direct detections of these objects, we may begin to understand their formation and evolution. Additionally, exocomets represent an enticing avenue forward to understand habitably in the context of water and organic molecule delivery to the terrestrial planet zone \citep{Anslow2026}. The continued detection and characterization of exocomets will provide crucial insights to understanding planet formation and habitability. 

\section{Acknowledgements}

M.A.M. acknowledges support for part of this research from the National Aeronautics and Space Administration (NASA) under award number 19-ICAR19\_2-0041.  
W.H. received funding through the NASA Hubble Fellowship grant HST-HF2-51531 awarded by STScI, which is operated by the Association of Universities for Research in Astronomy, Inc., for NASA, under contract NAS5-26555.
T.W. acknowledges support received under grant number 80NSSC25K0115 from the TESS Cycle 7 Guest Investigator Program. DZS acknowledges funding support from JWST GO 5959, which was provided by NASA through a grant from the Space Telescope Science Institute.

The TESS data presented in this article were obtained from the Mikulski Archive for Space Telescopes (MAST) at the Space Telescope Science Institute. The specific observations analyzed can be accessed via \href{https://doi.org/10.17909/sedq-sq32}{doi: 10.17909/sedq-sq32}.

\software{\texttt{astropy} \citep{astropy:2013,astropy:2022}}, \texttt{matplotlib} \citep{matplotlib}, \texttt{numpy} \citep{numpy}, scipy \citep{scipy}, \texttt{lightkurve} \citep{lightkurve}

\clearpage
\bibliography{References}{}
\bibliographystyle{aasjournalv7}


\clearpage
\appendix
\label{sec:app}
\section{Exocomet Radius Calculation}
\label{subsec:radius}
Here we describe our calculations of exocomet radii shown in Figures \ref{fig:sizedist} and \ref{fig:smavradius}. These equations are used in \cite{gibson2025} (Eqns B1--B3) and are found to produce results consistent within $\sim$0.5 km to alternative methods of estimating exocomet radii (see \cite{gibson2025} for further discussion). The measured absorption depth and transit duration, along with the stellar mass and radius, are used to convert to radius:

\begin{equation}
\label{eqn:radieq1}
AD \simeq 5 \times 10^{-5} \left(\frac{\dot{M}_{1\mathrm{au}}}{10^{5}\mathrm{kg s^{-1}}}\right) \left(\frac{q}{1 \mathrm{au}}\right)^{-1/2}\left(\frac{M_*}{M_{\odot}}\right).
\end{equation}

q is the orbital periastron distance, defined as 

\begin{equation}
\label{eqn:sma}
    q=\left(\frac{4GM_{*}\Delta t^{2})}{\pi^{2}R_{*}^2}\right),
\end{equation}

where $\Delta t$ is the observed transit duration. Because the eccentricity of an object's orbit cannot be constrained from a single transit event, we make the oversimplified assumption that $e=0$ and the periastron distance is equivalent to the comet's semi-major axis. In reality, most transiting exocomets are likely on highly eccentric orbits, but the true orbital eccentricity of any exocomet cannot be estimated with the available data.  $\dot{M}_{1\mathrm{au}}$ is the dust production rate of the exocomet 1 AU from the star, which is defined in \cite{lecavelier:2022} as

\begin{equation}
\label{eqn:radeq3}
    \dot{M}_{1\mathrm{au}} \simeq 3.5\times 10^{10} \mathrm{kg s^{-1}}\left(\frac{R}{30 \mathrm{km}}\right)^{2},
\end{equation}

where R is the exocomet radius. We deviate from the \cite{lecavelier:2022} $\dot{M}_{1\mathrm{au}}$ calculation, which scaled observations of the comet Hale–Bopp, and use the convention for extreme debris disks outlined in \cite{gibson2025} instead, which drop the luminosity factor and use the RZ Psc mass-loss rate from \cite{su:2023}.

\section{Stellar Variability GP}
\label{subsec:GP}

\begin{figure*}[h!]
    \centering
    \includegraphics[width=1\linewidth]{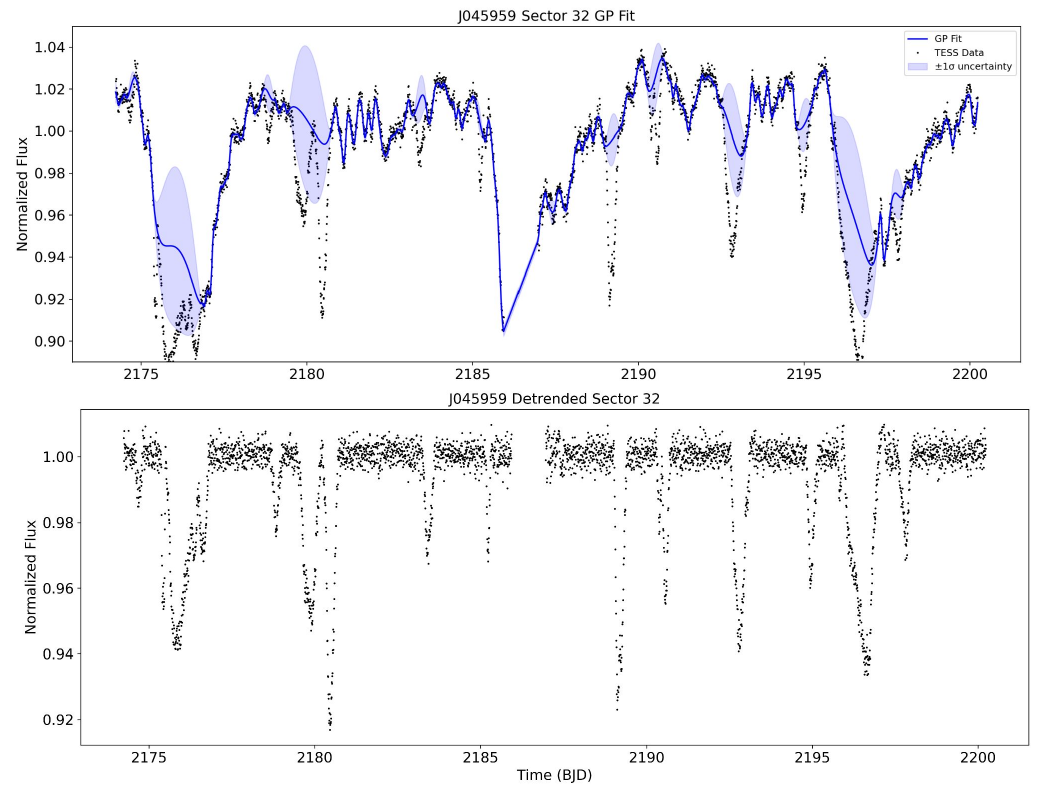}
    \caption{GP fit for Sector 32 of J045959. \textit{Top panel:} The normalized QLP light curve of J045959 Sector 32 before removing stellar variability with a GP. The median GP value is shown with the solid blue line, and the 1$\sigma$ uncertainties are shaded in blue. The uncertainties are large in regions where exocomet candidates and variability of uncertain origins were masked prior to performing the GP fit. \textit{Bottom panel:} The normalized QLP light curve of J045959 Sector 32 after removing stellar variability. The exocomet transits are readily identifiable from the detrended baseline.}
    \label{fig:wiseGPcomp}
\end{figure*}

\begin{figure*}[h!]
    \centering
    \includegraphics[width=1\linewidth]{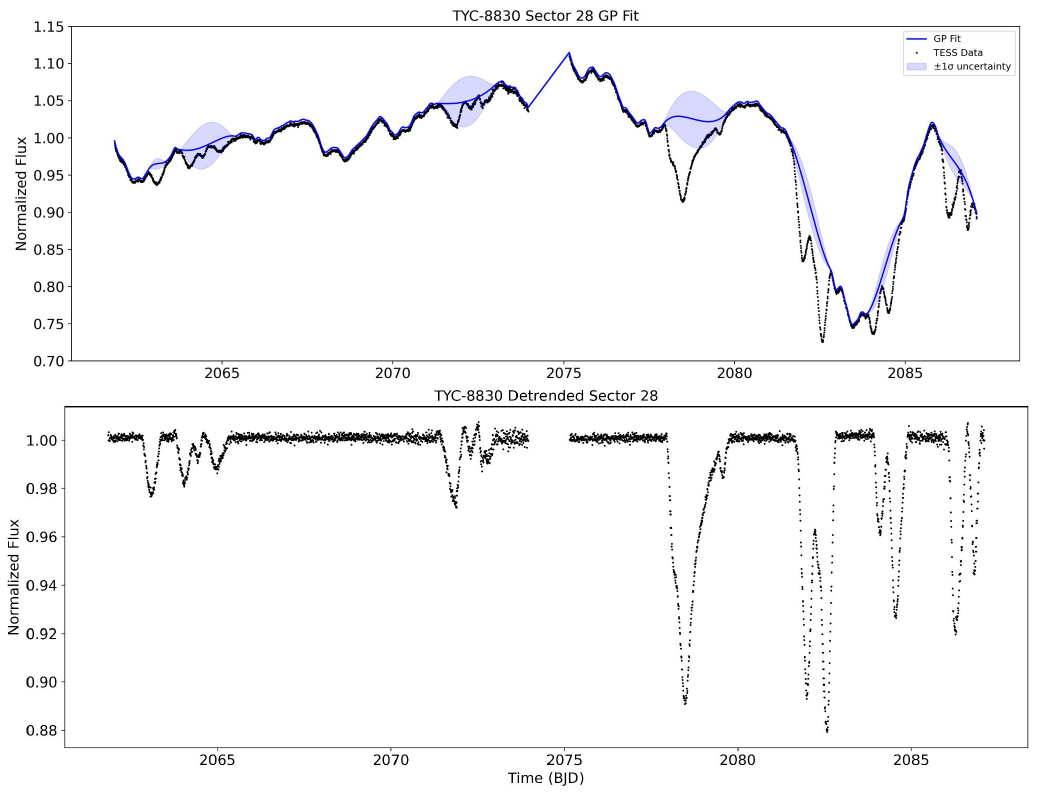}
    \caption{GP fit for Sector 28 of TYC-8830. \textit{Top panel:} The normalized QLP light curve of TYC-8830 Sector 28 before removing stellar variability with a GP. The median GP value is shown with the solid blue line, and the 1$\sigma$ uncertainties are shaded in blue. The uncertainties are large in regions where exocomet candidates and transiting debris were masked out prior to preforming the GP fit. \textit{Bottom panel:} The normalized QLP light curve of TYC-8830 Sector 28 after removing stellar variability. The exocomet and other debris transits are distinct from the detrended baseline.}
    \label{fig:tycGPcomp}
\end{figure*}

To mitigates bias in inferred transit shapes relative to the local baseline flux, we use the GP architecture framework from \cite{wainer2026} \citep{gibson2025}.
Specifically, we fit the flux points not in transit with the sum of an exponential-sine-squared kernel, which models strictly periodic rotational modulation, and a Matérn-3/2 kernel, which captures nonperiodic, correlated variability. Each component has an independently fitted amplitude and characteristic timescale, with an additional diagonal jitter term representing uncorrelated noise. With this model, we then predict the stellar variability through the masked transit points, giving flux and flux uncertainty predictions. Figures \ref{fig:wiseGPcomp} and \ref{fig:tycGPcomp} demonstrate the efficacy of this technique for identifying exocomet transits, which may otherwise be confused with stellar variability (and vice versa). The top panel of both figures shows light curves and their GP fits before stellar variability is removed. Exocomet transits, especially small comets, are difficult to identify in the midst of the stellar variability. The bottom panel of both figures shows the same light curves, but with stellar variability removed by the GP. With a flat baseline, exocomets and other transiting debris are distinct, easily identifiable features.

\section{Additional Light Curves}

\begin{figure*}[h!]
    \centering
    \includegraphics[width=1\linewidth]{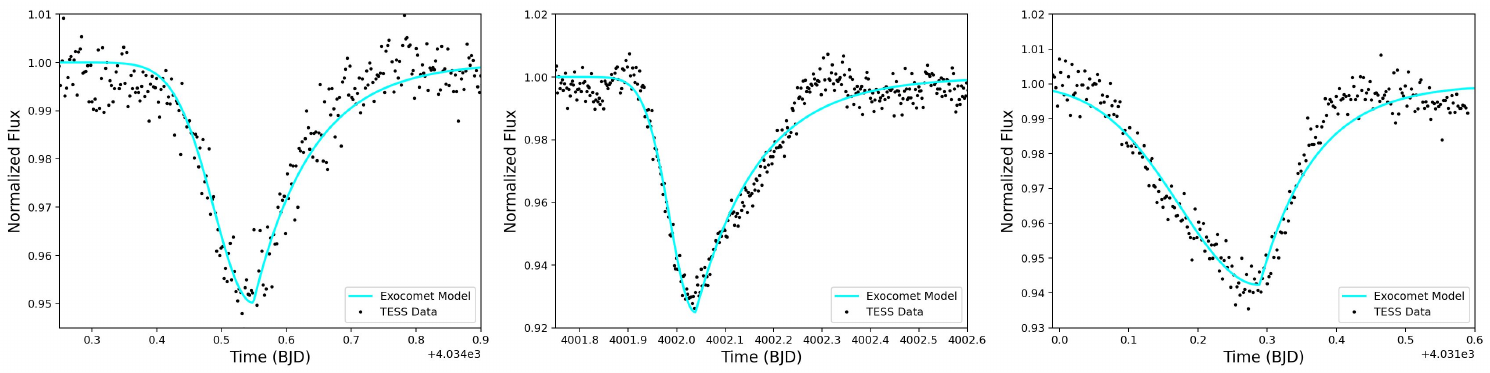}
    \caption{From left to right: A classic shark-fin exocomet transit, a classic shark-fin transit with a flux increase before ingress, and a reverse shark-fin transit.}
    \label{fig:extransits}
\end{figure*}

Here we provide additional light curves depicting an example of each transit morphology we observe and discuss in Sections \ref{subsec:cometsvdust} and \ref{subsec:modelcomplex}. We give the morphologies the following categorizations:

\textit{Classic shark-fin:} Asymmetric transits with sharp ingresses and egresses that gradually decay back to baseline. This is the characteristic exocomet transit shape (panel 1 in Figure \ref{fig:extransits}); 

\textit{Flux increase:} Transits that demonstrate a $\sim 1-2\%$ flux increase before ingress (panel 2 in Figure \ref{fig:extransits});

\textit{Reverse shark-fin:} A transit that demonstrates the opposite asymmetry from a classic shark-fin. The ingress gradually decays to a minimum, and the egress experiences a sharp return back to baseline (panel 3 in Figure \ref{fig:extransits});

\begin{figure*}[h!]
    \centering
    \includegraphics[width=1\linewidth]{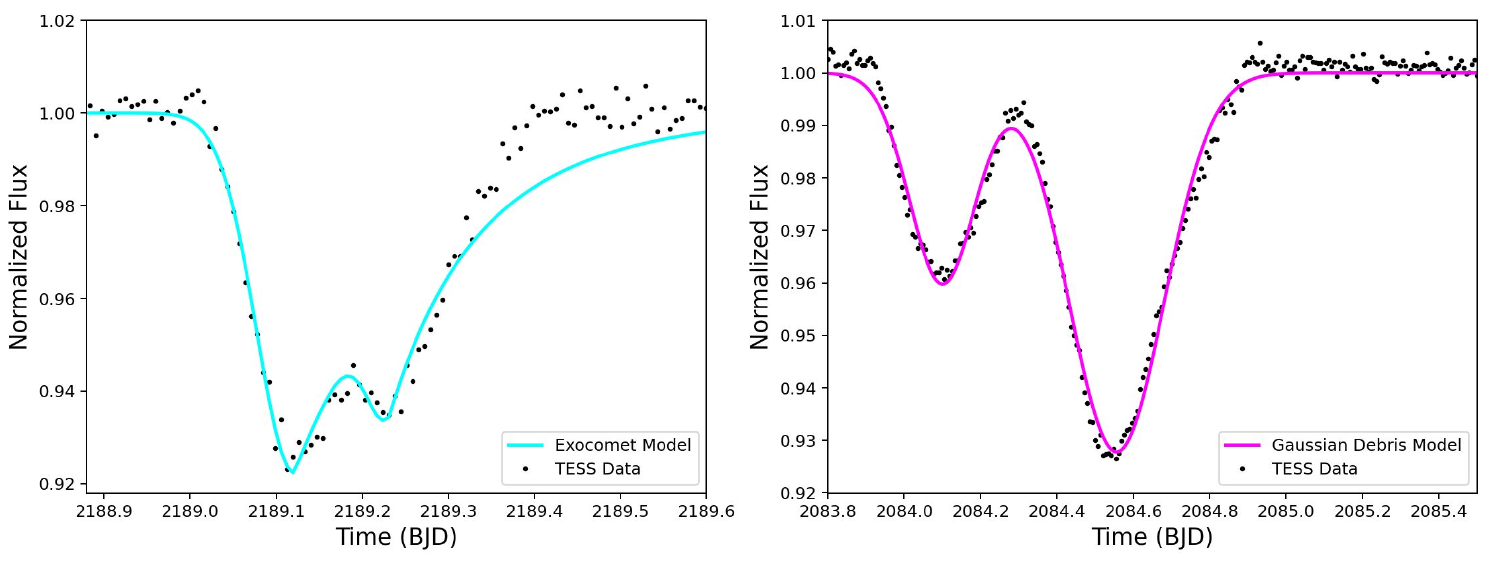}
    \caption{Left: A 2-component exocomet transit. Right: a 2-component Gaussian debris transit.}
    \label{fig:exmultitransits}
\end{figure*}

\textit{Multi-component transits:} Transits with multiple minima from overlapping exocomets (panel 1 in Figure \ref{fig:exmultitransits});

\textit{Gaussian transits:} Short-duration, shallow, symmetric transits with a Gaussian shape. It is unclear if these transits are the result of exocomets, dust clouds, or other transiting debris (Section \ref{subsec:cometsvdust}; panel 2 in Figure \ref{fig:exmultitransits}).

\end{document}